\documentclass[11pt,a4paper]{article}

\usepackage[T1]{fontenc}
\usepackage[margin=1in]{geometry}
\usepackage{graphicx}
\usepackage{amsmath}
\usepackage{amssymb}
\usepackage{booktabs}
\usepackage{multirow}
\usepackage{array}
\usepackage{rotating}
\usepackage{tabularx}
\usepackage{caption}
\usepackage{subcaption}
\usepackage{xcolor}
\usepackage[square,numbers,sort&compress]{natbib}
\usepackage{hyperref}

\hypersetup{colorlinks=true,linkcolor=blue,citecolor=blue,urlcolor=blue}
\title{Dense-Prompt-Guided Adaptation of the Segment Anything Model for Fully Automatic Multiple Sclerosis Lesion Segmentation}
\author{
	Shideh Maleki$^{1}$, Mohammad Reza Mohammadi$^{1}$, Mohsen Soryani$^{1,*}$\\[4pt]
	\small $^{1}$School of Computer Engineering, Iran University of Science and Technology, Tehran, Iran\\[3pt]
	\small E-mail: shmaleki1378@gmail.com (Shideh Maleki)\\
	\small mrmohammadi@iust.ac.ir (Mohammad Reza Mohammadi)\\
	\small soryani@iust.ac.ir (Mohsen Soryani)\\[2pt]
	\small $^{*}$Corresponding author: soryani@iust.ac.ir
}
\date{}

\begin{document}
\maketitle

\begin{abstract}
Multiple sclerosis (MS) lesion segmentation in magnetic resonance imaging (MRI) is challenging due to the small size, irregular shape, and low contrast of lesions. Although the Segment Anything Model (SAM) has strong generalization ability in natural image segmentation, its direct use in medical imaging is limited by manual prompt dependence and the domain gap between natural and medical images. We propose a fully automatic dense-prompt-guided framework that adapts SAM to multimodal MRI without full fine-tuning. Fluid-attenuated inversion recovery (FLAIR),
T1-weighted, and T2-weighted images are processed by the SAM image encoder and a parallel HarDNet-85-based dense-prompt branch with a lightweight Small Decoder, whose output is fused with the SAM image embedding for automatic mask prediction. Lightweight adapters are incorporated into the image encoder and mask decoder, while a query-conditioned HyPAdapter dynamically
generates projection weights from decoder
query tokens. A two-stage training strategy progressively activates encoder-side adaptation while keeping the original encoder parameters frozen. On the MSSEG 2016 test set, the proposed framework achieved a mean Dice
similarity coefficient (DSC) of 71.49\% and a mean
intersection over union (mIoU) of 62.12\% over
lesion-containing slices.
Adding the query-conditioned HyPAdapter increased mean DSC by 
9.87 percentage points compared with the configuration using 
dense guidance and standard adapters.
\end{abstract}


\section{Introduction}
\label{sec:introduction}

Multiple sclerosis (MS) is a chronic demyelinating disease of the central nervous system characterized by lesions in the brain and spinal cord \cite{baecher2018multiple,thompson2018diagnosis}. Magnetic resonance imaging (MRI) is central to MS diagnosis and monitoring, with FLAIR, T1-weighted, and T2-weighted imaging providing complementary information about lesion appearance and tissue characteristics \cite{rocca2023emerging,barkhof20252024}. Manual delineation of MS lesions is time-consuming and may vary across experts, motivating automated segmentation methods that can improve consistency and reduce analysis time \cite{garcia2013review,shoeibi2021applications}.

Deep learning, particularly convolutional neural networks and encoder--decoder architectures, has advanced automatic MS lesion segmentation \cite{valverde2016multiple,mckinley2021simultaneous,sarica2023dense}. However, small and irregular lesions, inter-patient variability, and severe class imbalance remain major challenges. Moreover, task-specific models may not fully exploit knowledge learned from large-scale visual data, motivating more generalizable segmentation frameworks based on pretrained representations.

Foundation models such as the Segment Anything Model (SAM) provide strong pretrained visual representations \cite{kirillov2023segment}. However, their direct application to MRI is limited by the domain gap between natural and medical images \cite{huang2024segment,cheng2023sammed2d}. SAM also relies on user-provided prompts, such as points, bounding boxes, or masks \cite{kirillov2023segment}, which limits its use in fully automatic clinical segmentation.

Existing adaptations of SAM to medical imaging include large-scale medical-domain training or fine-tuning, as in MedSAM and SAM-Med2D \cite{ma2024segment,cheng2023sammed2d}, and lightweight strategies based on adapters or low-rank parameter updates \cite{wu2025medical,zhang2023customized}. Automatic prompt generation and self-prompting methods have also been explored to reduce manual interaction \cite{shaharabany2023autosam,gaillochet2024automating,xie2025self}. Nevertheless, most existing approaches target general medical segmentation rather than the small, sparse, irregular, and low-contrast lesions characteristic of MS. This motivates a framework that combines lesion-aware spatial guidance, multimodal MRI adaptation, and prompt-free inference.

To address these limitations, we develop a fully automatic SAM-based framework that combines image-conditioned dense guidance with lightweight adaptation. Inspired by the image-driven prompting principle of AutoSAM \cite{shaharabany2023autosam}, a HarDNet-85-based auxiliary branch with a compact decoder generates a dense representation from multimodal MRI that is aligned with the SAM image feature space. Unlike AutoSAM, which uses a frozen SAM backbone with a separate prompt generator, our framework jointly optimizes the dense-guidance branch, mask decoder, and lightweight adaptation modules for the target domain.

The decoder adaptation is inspired by the Hyper-Prompting Adapter of Medical SAM Adapter \cite{wu2025medical}. Unlike its external prompt-conditioned mechanism, our approach generates dynamic adapter projections from the internal mask and intersection over union (IoU)
query representations of the SAM decoder. This modification enables hyper-adaptation without externally supplied prompts. A two-stage optimization strategy first stabilizes dense guidance and decoder-side adaptation and then activates encoder-side adapters while keeping the original pretrained encoder parameters frozen.

The main contributions of this work are summarized as follows:
\begin{itemize}
	
	\item We develop a fully automatic SAM-based framework for multimodal MS lesion segmentation that integrates image-conditioned dense spatial guidance with lightweight adaptation of the image encoder and mask decoder.
	
	\item We introduce a query-conditioned HyPAdapter that dynamically generates adapter projections from internal mask and IoU query representations, enabling hyper-adaptation without externally supplied prompts.
	
	\item We employ a two-stage optimization strategy that progressively introduces encoder-side adaptation while preserving the pretrained image-encoder parameters, and investigate the contributions of the framework components through ablation studies on MSSEG 2016.
	
\end{itemize}
\section{Related Work}
\label{sec:related_work}

\subsection{Deep Learning Methods for MS Lesion Segmentation}

Deep learning methods for MS lesion segmentation have extensively used convolutional neural networks (CNNs) and multimodal MRI. Early approaches include the cascaded multichannel CNN of Valverde et al. \cite{valverde2016multiple}, the multi-scale 3D DeepMedic architecture \cite{kamnitsas2017efficient}, and DeepSCAN, which incorporates contextual information for joint lesion and brain segmentation \cite{mckinley2021simultaneous}.

Encoder--decoder architectures, particularly U-Net variants, have also been widely explored. Representative methods include a dense residual U-Net for multi-sequence 3D MRI \cite{sarica2023dense}, a multi-arm U-Net with dense input and skip connections \cite{krishnan2023multi}, and U-Net++ evaluated across datasets acquired under different imaging conditions \cite{badea2025toward}. Other approaches incorporate anatomical context or multi-view information, including the context-dependent framework of Placidi et al. \cite{placidi2025context} and the slice-wise DenseLes model \cite{katona2026denseles}.

Although these methods have achieved promising results, they are generally task-specific and depend on the available annotations, imaging modalities, and acquisition settings. Their robustness may therefore decrease across scanners or imaging protocols, motivating the use of pretrained foundation models that can transfer broader visual knowledge to medical image segmentation.

\subsection{Adaptation of SAM for Medical Image Segmentation}

Medical adaptations of the Segment Anything Model (SAM) \cite{kirillov2023segment} have mainly followed two directions. Large-scale medical-domain approaches such as MedSAM \cite{ma2024segment} and SAM-Med2D \cite{cheng2023sammed2d} adapt SAM using extensive medical image datasets and different prompt types. In contrast, parameter-efficient approaches modify only a limited portion of the model. Medical SAM Adapter \cite{wu2025medical} introduces lightweight adapters and prompt-conditioned hyper-adaptation, while SAMed \cite{zhang2023customized} applies low-rank adaptation to the SAM image encoder.

These approaches demonstrate that SAM can be adapted to medical data without necessarily fully fine-tuning all pretrained parameters. However, they primarily target general medical structures rather than the small, sparse, and low-contrast lesions observed in MS, and several still rely on target-related prompts during segmentation.

\subsection{Automatic Prompt Generation for SAM}

To reduce SAM's dependence on manual prompts, several studies have investigated automatic prompting and self-prompting strategies. AutoSAM \cite{shaharabany2023autosam} replaces the standard prompt-conditioning mechanism with an auxiliary encoder that derives image-based guidance for a frozen SAM model, enabling fully automatic segmentation. Self-Prompt SAM \cite{xie2025self} instead generates auxiliary masks from multi-scale features and derives point and bounding-box prompts while incorporating adaptation modules for three-dimensional medical images.

Proietto Salanitri et al.~\cite{proietto2026sam} proposed MS-SAMLess for fully automatic MS lesion segmentation and evaluated it on the MSLesSeg dataset. During training, SAM guides a network that learns dense prompts from MRI. At inference, a lightweight convolutional aggregator converts these prompts into a lesion mask. Our framework retains the SAM mask decoder at inference and supplies it with dense guidance from multimodal MRI. Within this decoder, the HyPAdapter dynamically
generates up-projection weights from the mask
and IoU query tokens.
Table~\ref{tab:related_work_summary} summarizes the main characteristics of representative MS lesion segmentation and SAM-based medical image segmentation methods.

\begin{sidewaystable}
	\caption{
		Comparison of representative MS lesion segmentation and SAM-based medical image segmentation methods.
		FM: Foundation Model;
		FA: Fully Automatic;
		AP: Automatic Prompt;
		LA: Lightweight Adaptation.
		-- indicates that the property is not reported or not supported; N/A indicates not applicable.
		MS-SAMLess\textsuperscript{*} uses SAM only during training.
		FLAIR is used as the input modality in the authors' 
		released training and testing configurations.
	}
	\label{tab:related_work_summary}
	
	\centering
	\small
	\setlength{\tabcolsep}{4pt}
	\renewcommand{\arraystretch}{1.12}
	
	\begin{tabular*}{\textheight}{
			@{\extracolsep{\fill}}
			lcccccccc
		}
		\toprule
		\textbf{Study} &
		\textbf{Category} &
		\textbf{Dim.} &
		\textbf{Dataset / Domain} &
		\textbf{Modalities} &
		\textbf{FM} &
		\textbf{FA} &
		\textbf{AP} &
		\textbf{LA} \\
		\midrule
		
		Valverde et al. \cite{valverde2016multiple}
		& CNN
		& 3D
		& MS lesion
		& T2 + FLAIR
		& -- & \checkmark & N/A & -- \\
		
		Kamnitsas et al. \cite{kamnitsas2017efficient}
		& CNN
		& 3D
		& MS lesion
		& MPRAGE + FLAIR + T2 + PD + GE
		& -- & \checkmark & N/A & -- \\
		
		McKinley et al. \cite{mckinley2021simultaneous}
		& CNN
		& 3D-to-2D
		& MS lesion
		& T1 + FLAIR
		& -- & \checkmark & N/A & -- \\
		
		Sarica et al. \cite{sarica2023dense}
		& U-Net
		& Multi-planar 2D
		& MS lesion
		& T1 + T2 + FLAIR
		& -- & \checkmark & N/A & -- \\
		
		Krishnan et al. \cite{krishnan2023multi}
		& U-Net
		& 3D
		& MS lesion
		& T2
		& -- & \checkmark & N/A & -- \\
		
		Badea et al. \cite{badea2025toward}
		& U-Net
		& 2D
		& MS lesion
		& T1 + T2 + FLAIR + PD
		& -- & \checkmark & N/A & -- \\
		
		Placidi et al. \cite{placidi2025context}
		& CNN
		& Multi-planar 2D
		& MS lesion
		& FLAIR
		& -- & \checkmark & N/A & -- \\
		
		DenseLes \cite{katona2026denseles}
		& CNN
		& Slice-wise 2D
		& MS lesion
		& FLAIR
		& -- & \checkmark & N/A & -- \\
		
		\midrule
		
		MedSAM \cite{ma2024segment}
		& SAM-based
		& 2D
		& General medical
		& Various medical modalities
		& \checkmark & -- & -- & -- \\
		
		SAM-Med2D \cite{cheng2023sammed2d}
		& SAM-based
		& 2D
		& General medical
		& Various medical modalities
		& \checkmark & -- & -- & -- \\
		
		Medical SAM Adapter \cite{wu2025medical}
		& SAM-based
		& 2D
		& General medical
		& Various medical modalities
		& \checkmark & -- & -- & \checkmark \\
		
		SAMed \cite{zhang2023customized}
		& SAM-based
		& 2D
		& General medical
		& Various medical modalities
		& \checkmark & -- & -- & \checkmark \\
		
		AutoSAM \cite{shaharabany2023autosam}
		& SAM-based
		& 2D
		& General medical
		& Various medical modalities
		& \checkmark & \checkmark & \checkmark & -- \\
		
		Automatic MedSAM \cite{gaillochet2024automating}
		& SAM-based
		& 2D
		& General medical
		& Various medical modalities
		& \checkmark & \checkmark & \checkmark & \checkmark \\
		
		Self-Prompt-SAM \cite{xie2025self}
		& SAM-based
		& 3D
		& General medical
		& Various medical modalities
		& \checkmark & \checkmark & \checkmark & \checkmark \\
		
		MS-SAMLess\textsuperscript{*}~\cite{proietto2026sam}
		& SAM-based & 2D & MS lesion & FLAIR
		& \checkmark & \checkmark & \checkmark & -- \\
		
		\midrule
		
		\textbf{Proposed Method}
		& \textbf{SAM-based}
		& \textbf{2D}
		& \textbf{MS lesion}
		& \textbf{T1 + T2 + FLAIR}
		& \textbf{\checkmark}
		& \textbf{\checkmark}
		& \textbf{\checkmark}
		& \textbf{\checkmark} \\
		
		\bottomrule
	\end{tabular*}
	
\end{sidewaystable}
\section{Methods}
\label{sec:methods}

\subsection{Framework Overview}
\label{subsec:method_overview}

\begin{figure*}[t]
	\centering
	\includegraphics[width=\textwidth]{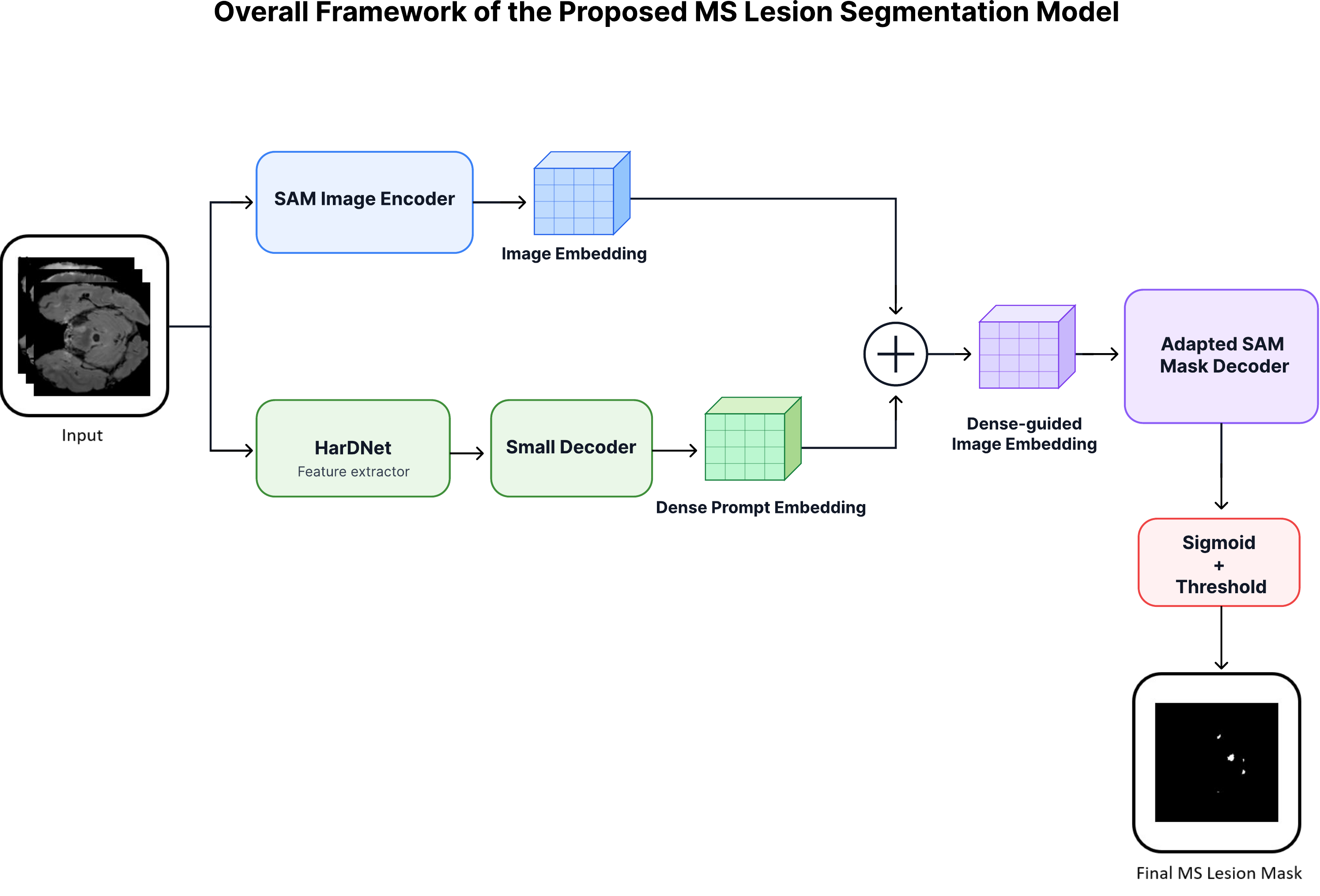}
	\caption{
		Overview of the proposed framework. A multimodal MRI slice is processed by the SAM image encoder and a parallel dense-prompt branch. The two branches generate aligned image and dense prompt embeddings, which are combined and processed by the adapted SAM mask decoder. The dense-prompt branch enables prompt-free operation.
	}
	\label{fig:proposed_framework}
\end{figure*}

The overall architecture of the proposed framework is illustrated in
Fig.~\ref{fig:proposed_framework}. The framework adapts the Segment Anything
Model (SAM) \cite{kirillov2023segment} for fully automatic multiple sclerosis
(MS) lesion segmentation by combining a lesion-aware dense-prompt branch,
lightweight adaptation of the SAM image encoder and mask decoder, and a
two-stage training strategy. No manually specified prompts are required during
inference.

Let
\begin{equation}
	\mathbf{X}
	\in
	\mathbb{R}^{B\times3\times256\times256}
\end{equation}
denote a batch of two-dimensional MRI slices, where the three channels
correspond to FLAIR, T1-weighted, and T2-weighted modalities. The input is
processed in parallel by the SAM ViT-B image encoder and an auxiliary
dense-prompt branch. After SAM's native preprocessing, the image encoder
produces
\begin{equation}
	\mathbf{E}_{\mathrm{img}}
	=
	\mathcal{F}_{\mathrm{SAM}}(\mathbf{X}),
	\qquad
	\mathbf{E}_{\mathrm{img}}
	\in
	\mathbb{R}^{B\times256\times64\times64}.
	\label{eq:sam_image_embedding}
\end{equation}

In parallel, HarDNet-85 \cite{chao2019hardnet} and a lightweight Small Decoder
produce a lesion-aware dense embedding:
\begin{equation}
	\mathbf{E}_{\mathrm{aux}}
	=
	\mathcal{D}_{\mathrm{small}}
	\left(
	\mathcal{F}_{\mathrm{HarDNet}}(\mathbf{X})
	\right),
	\qquad
	\mathbf{E}_{\mathrm{aux}}
	\in
	\mathbb{R}^{B\times256\times64\times64}.
	\label{eq:aux_dense_embedding}
\end{equation}

Since both branches produce representations with identical dimensions, they
are combined through element-wise addition:
\begin{equation}
	\mathbf{E}_{\mathrm{dg}}
	=
	\mathbf{E}_{\mathrm{img}}
	+
	\mathbf{E}_{\mathrm{aux}},
	\qquad
	\mathbf{E}_{\mathrm{dg}}
	\in
	\mathbb{R}^{B\times256\times64\times64},
	\label{eq:dense_guided_embedding}
\end{equation}
where \(\mathbf{E}_{\mathrm{dg}}\) denotes the dense-guided image embedding.
Thus, the auxiliary representation acts as a lesion-aware dense prompt that
augments the pretrained SAM representation rather than serving as an
independent segmentation output.

The dense-guided representation is processed by the adapted SAM mask decoder.
Standard adapters provide domain-specific residual adaptation, while the
proposed query-conditioned HyPAdapter dynamically generates projection weights
from the decoder query tokens. The resulting lesion logits are converted into
a probability map using the sigmoid function:
\begin{equation}
	\hat{Y}
	=
	\sigma
	\left(
	D_{\mathrm{mask}}
	\left(
	E_{\mathrm{dg}}, Q_0
	\right)
	\right),
	\qquad
	\hat{Y}
	\in
	[0,1]^{B\times1\times256\times256},
	\label{eq:mask_prediction}
\end{equation}
where \(D_{\mathrm{mask}}\) denotes the adapted SAM mask decoder and
\(Q_0\) represents its initial mask and IoU query tokens. Training follows
the two-stage strategy described in Sec.~\ref{subsec:two_stage}.

\subsection{Dense Prompt Generation with HarDNet and Small Decoder}
\label{subsec:dense_prompt}

\begin{figure}[t]
	\centering
	\includegraphics[width=\linewidth]{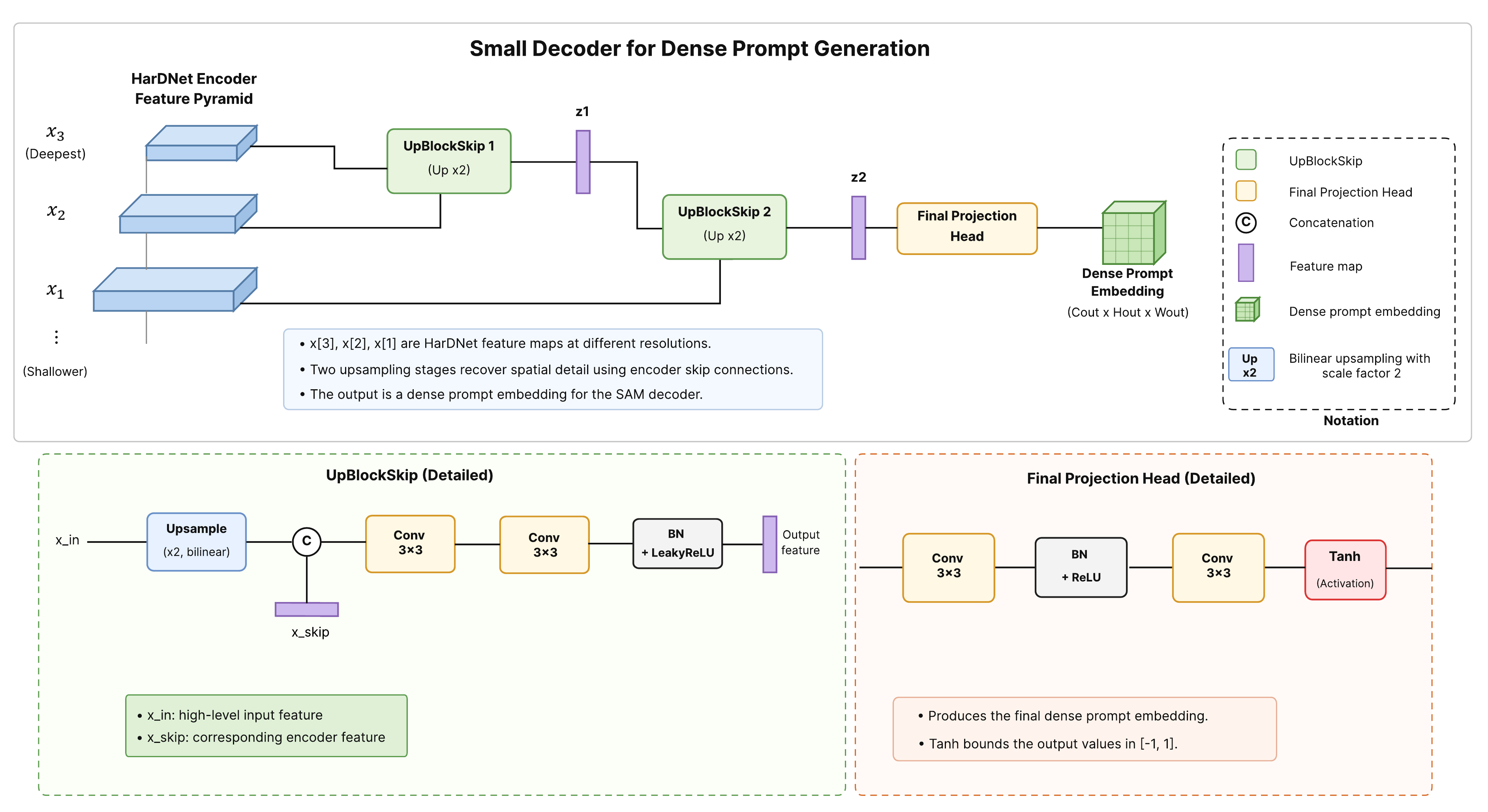}
	\caption{
		Structure of the proposed dense prompt generation branch. HarDNet-85
		extracts three multi-scale feature maps, denoted by
		\(\mathbf{x}_{1}\), \(\mathbf{x}_{2}\), and \(\mathbf{x}_{3}\).
		The Small Decoder progressively upsamples the deepest representation and
		combines it with higher-resolution features through two UpBlockSkip
		modules. A final projection block maps the fused representation to a
		\(256\times64\times64\) dense prompt embedding that is aligned with the
		SAM image embedding.
	}
	\label{fig:dense_prompt_branch}
\end{figure}

As shown in Fig.~\ref{fig:dense_prompt_branch}, the dense-prompt branch consists
of HarDNet-85 followed by a lightweight Small Decoder that maps multi-scale MRI
features to the SAM embedding space.

HarDNet-85, initialized with ImageNet-pretrained weights, is used to extract
hierarchical MRI features. Its harmonic dense connectivity promotes feature
reuse while reducing the number of connections compared with conventional
densely connected networks \cite{chao2019hardnet}. From its six HarDBlocks,
three intermediate feature maps are selected for the Small Decoder:
\[
\mathbf{x}_{1}\in\mathbb{R}^{B\times192\times64\times64},
\qquad
\mathbf{x}_{2}\in\mathbb{R}^{B\times320\times32\times32},
\qquad
\mathbf{x}_{3}\in\mathbb{R}^{B\times720\times16\times16}.
\]
These representations provide complementary fine spatial detail and deeper
lesion-related context for subsequent multi-scale fusion.

The Small Decoder contains two UpBlockSkip modules followed by a projection
block. Each UpBlockSkip upsamples its main input by a factor of two using
bilinear interpolation, concatenates it with the corresponding
higher-resolution feature, and applies two \(3\times3\) convolutional layers
with batch normalization and LeakyReLU activation. Let
\(\mathcal{U}_{i}(\mathbf{a},\mathbf{s})\) denote the \(i\)-th UpBlockSkip
operation, where \(\mathbf{a}\) and \(\mathbf{s}\) are the main and skip inputs,
respectively.

First, \(\mathbf{x}_{3}\) is upsampled and fused with \(\mathbf{x}_{2}\):
\begin{equation}
	\mathbf{z}_{1}
	=
	\mathcal{U}_{1}(\mathbf{x}_{3},\mathbf{x}_{2}),
	\qquad
	\mathbf{z}_{1}
	\in
	\mathbb{R}^{B\times320\times32\times32}.
	\label{eq:first_upblock_output}
\end{equation}
The resulting representation is then upsampled and combined with
\(\mathbf{x}_{1}\):
\begin{equation}
	\mathbf{z}_{2}
	=
	\mathcal{U}_{2}(\mathbf{z}_{1},\mathbf{x}_{1}),
	\qquad
	\mathbf{z}_{2}
	\in
	\mathbb{R}^{B\times192\times64\times64}.
	\label{eq:second_upblock_output}
\end{equation}
This progressive fusion combines deep contextual information with
higher-resolution spatial detail.

Finally, a projection block maps \(\mathbf{z}_{2}\) from 192 to 256 channels
while preserving its \(64\times64\) spatial resolution. The block consists of
two \(3\times3\) convolutions, with batch normalization and ReLU applied after
the first convolution. A hyperbolic tangent activation produces
\begin{equation}
	\mathbf{E}_{\mathrm{aux}}
	=
	\tanh
	\left(
	\mathcal{P}(\mathbf{z}_{2})
	\right),
	\qquad
	\mathbf{E}_{\mathrm{aux}}
	\in
	\mathbb{R}^{B\times256\times64\times64},
	\label{eq:dense_prompt_projection}
\end{equation}
where \(\mathcal{P}(\cdot)\) denotes the final projection block.

Because \(\mathbf{E}_{\mathrm{aux}}\) matches the spatial and channel
dimensions of the SAM image embedding, it is directly combined with
\(\mathbf{E}_{\mathrm{img}}\) as defined in
Eq.~\eqref{eq:dense_guided_embedding}. The \(\tanh\) activation bounds the
auxiliary representation to \([-1,1]\), providing a controlled residual
guidance signal.

\subsection{Adapter-Based SAM Adaptation}
\label{subsec:adapter}

Standard bottleneck adapters introduce trainable residual corrections into
selected SAM image-encoder and mask-decoder blocks while preserving their
original feature dimensions.

\begin{figure*}[t]
	\centering
	\includegraphics[width=0.82\textwidth]{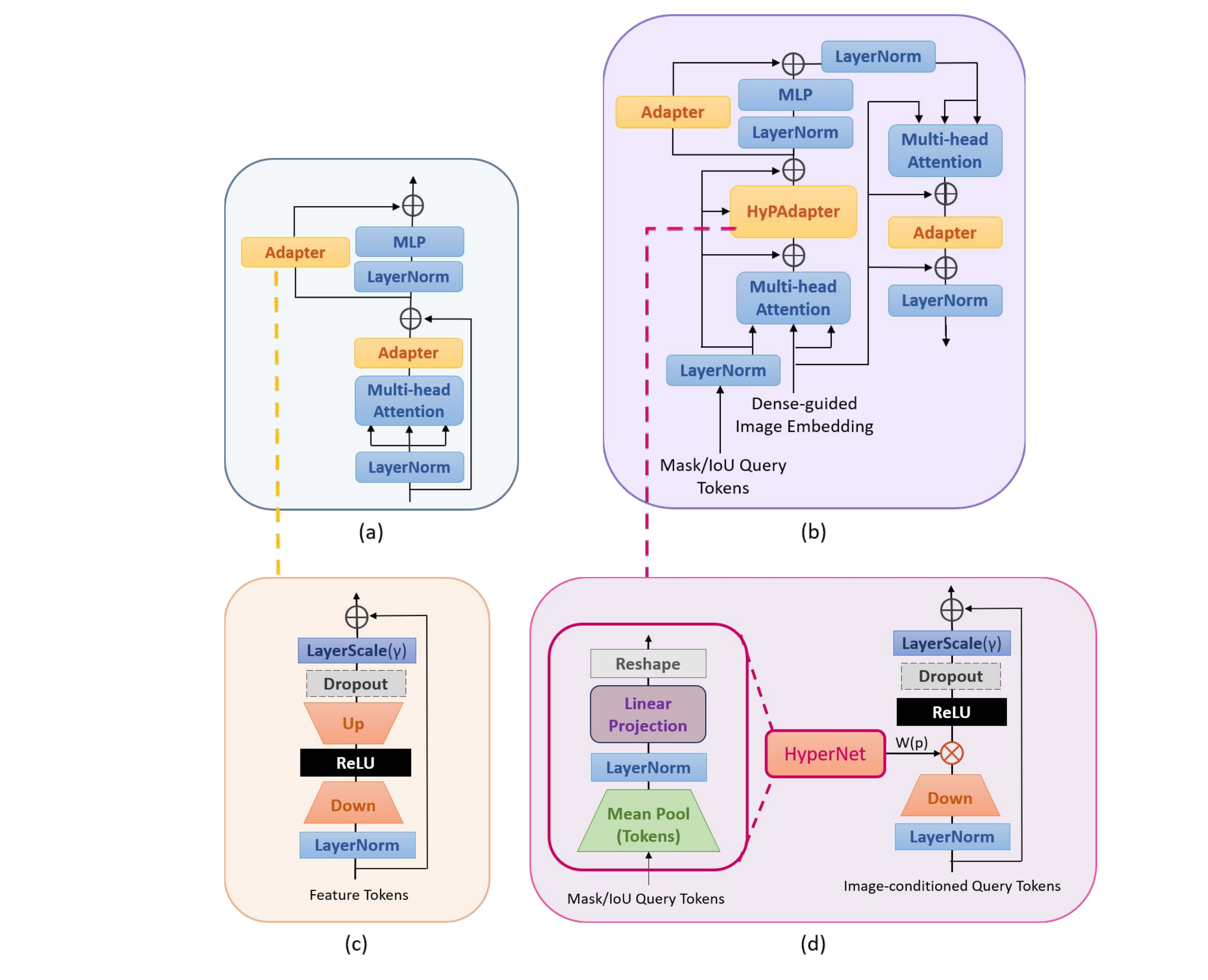}
	\caption{
		Adaptation modules used in the proposed framework.
		(a) Adapter-enhanced SAM image-encoder block.
		(b) Adapted SAM mask decoder.
		(c) Internal structure of the standard bottleneck adapter.
		(d) Internal structure of the query-conditioned HyPAdapter.
	}
	\label{fig:adaptation_modules}
\end{figure*}

Let
\(
\mathbf{x}\in\mathbb{R}^{B\times N\times D}
\)
denote intermediate feature tokens, where \(N\) is the number of tokens and
\(D\) is the feature dimension. As shown in
Fig.~\ref{fig:adaptation_modules}(c), the adapter first normalizes the input and
projects it into a low-dimensional bottleneck space:
\begin{equation}
	\mathbf{h}
	=
	\phi
	\left(
	\operatorname{LN}(\mathbf{x})
	\mathbf{W}_{\mathrm{down}}
	\right),
	\qquad
	\mathbf{W}_{\mathrm{down}}
	\in
	\mathbb{R}^{D\times d},
	\label{eq:adapter_down_projection}
\end{equation}
where \(d\ll D\) is the bottleneck dimension,
\(\operatorname{LN}(\cdot)\) denotes layer normalization, and
\(\phi(\cdot)\) is the ReLU activation.

The bottleneck representation is projected back to the original dimension and
added through a scaled residual connection:
\begin{equation}
	\mathcal{A}(\mathbf{x})
	=
	\mathbf{x}
	+
	\boldsymbol{\gamma}
	\odot
	\operatorname{Dropout}
	\left(
	\mathbf{h}\mathbf{W}_{\mathrm{up}}
	\right),
	\qquad
	\mathbf{W}_{\mathrm{up}}
	\in
	\mathbb{R}^{d\times D},
	\label{eq:standard_adapter}
\end{equation}
where
\(
\boldsymbol{\gamma}\in\mathbb{R}^{D}
\)
is a learnable LayerScale parameter. Its small initial value keeps the adapter
close to an identity mapping at the beginning of training and limits large
changes to the pretrained representations.

For the image-encoder adapters, the original and bottleneck dimensions are
\(D_{\mathrm{enc}}=768\) and \(d_{\mathrm{enc}}=64\), respectively. For the
mask-decoder adapters, they are \(D_{\mathrm{dec}}=256\) and
\(d_{\mathrm{dec}}=32\).

As illustrated in Fig.~\ref{fig:adaptation_modules}(a), two standard adapters
are inserted into each transformer block of the SAM image encoder after the
multi-head attention and MLP sublayers. Similarly, two adapters are inserted
into each adapted mask-decoder block after the corresponding attention and MLP
sublayers, as shown in Fig.~\ref{fig:adaptation_modules}(b).

\subsection{Query-Conditioned HyPAdapter}
\label{subsec:hypadapter}

Standard adapters use fixed down- and up-projection matrices after training and
therefore apply the same transformation to all samples. To address this limitation, we introduce a
query-conditioned HyPAdapter whose up-projection
weights are dynamically generated from the current
decoder query tokens
(Fig.~\ref{fig:adaptation_modules}(d)).

Let
\(
\mathbf{q}\in\mathbb{R}^{B\times N_q\times D}
\)
denote the current mask and IoU query tokens, where \(N_q\) is the number of
query tokens and \(D\) their embedding dimension. Mean pooling summarizes these
tokens into a query descriptor
\(
\mathbf{p}\in\mathbb{R}^{B\times D}.
\)
The descriptor is processed by the HyperNet to dynamically generate the
up-projection weights:
\begin{equation}
	\begin{aligned}
		p
		&=
		\frac{1}{N_q}
		\sum_{i=1}^{N_q} q_i,
		\qquad
		p \in \mathbb{R}^{B \times D},
		\\
		W(p)
		&=
		\operatorname{Reshape}_{d_h \times D}
		\left(
		\operatorname{LN}_{p}(p) W_g
		\right),
		\qquad
		W_g \in \mathbb{R}^{D \times (d_hD)}.
	\end{aligned}
\end{equation}

The pooled descriptor is projected to a vector of
length $d_hD$ and reshaped into a query-conditioned
projection matrix:
\begin{equation}
	\mathbf{W}(\mathbf{p})
	\in
	\mathbb{R}^{B\times d_h\times D}.
	\label{eq:dynamic_weight_shape}
\end{equation}
In the proposed mask decoder, \(D=256\) and \(d_h=32\). Thus, the up-projection is conditioned on the current decoder query representations rather than being defined by a fixed projection matrix shared across all samples.

Let
\(
x\in\mathbb{R}^{B\times N_q\times D}
\)
denote the image-conditioned query representation produced by the preceding
multi-head attention operation. It is first normalized and projected into the
intermediate adaptation space:
\begin{equation}
	h
	=
	\operatorname{LN}_{x}(x)W_{\mathrm{down}},
	\qquad
	W_{\mathrm{down}}
	\in
	\mathbb{R}^{D\times d_h},
	\label{eq:hypadapter_down}
\end{equation}
where
\(
h\in\mathbb{R}^{B\times N_q\times d_h}.
\)
The dynamically generated matrix maps this intermediate representation back to
the original query dimension, followed by ReLU, dropout, and scaled residual
addition:
\begin{equation}
	\mathcal{H}(x,q)
	=
	x
	+
	\gamma_h
	\odot
	\operatorname{Dropout}
	\left(
	\phi\left(hW(p)\right)
	\right),
	\label{eq:hypadapter_output}
\end{equation}
where
\(\phi(\cdot)\)
denotes the ReLU activation and
\(\gamma_h\in\mathbb{R}^{D}\)
is the learnable LayerScale parameter. Since
\(hW(p)\in\mathbb{R}^{B\times N_q\times D}\),
the HyPAdapter preserves the original query shape and can therefore be added
directly to \(x\).

\subsection{Two-Stage Training Strategy}
\label{subsec:two_stage}

Directly optimizing all adaptation modules from the beginning may introduce
unstable updates because the newly introduced dense-guidance and adaptation
components must be aligned with pretrained SAM representations. We therefore
employ a two-stage training strategy in which the set of trainable modules is
progressively expanded.

During Stage 1, the dense-prompt branch, the SAM mask decoder, the
decoder-side standard adapters, and the query-conditioned HyPAdapter are
trained jointly. The entire SAM image encoder, including the inserted
image-encoder adapters, remains frozen during this stage. This allows the
dense-guidance and decoder-side adaptation components to stabilize before
modifying the image-encoder representations.

During Stage 2, the image-encoder adapters are made trainable and optimized
jointly with all components trained in Stage 1. The original pretrained
parameters of the SAM image-encoder backbone remain frozen throughout both
stages. Thus, Stage 2 increases the domain-adaptation capacity of the model
without fully fine-tuning the pretrained image encoder.

This progressive training procedure separates the initial learning of
lesion-aware dense guidance and decoder-side adaptation from the subsequent
encoder-side adaptation, reducing early disturbance of the pretrained SAM
representations.

\subsection{Training Objective}

The framework is optimized using a combination of weighted binary
cross-entropy (WBCE) and Dice loss to address the severe imbalance between
lesion and background pixels. Let
\(
\mathbf{Y}\in\{0,1\}^{B\times1\times H\times W}
\)
and
\(
\hat{\mathbf{Y}}\in[0,1]^{B\times1\times H\times W}
\)
denote the ground-truth lesion mask and predicted probability map,
respectively. The WBCE loss is defined as
\begin{equation}
	\mathcal{L}_{\mathrm{WBCE}}
	=
	-\frac{1}{M}
	\sum_{j=1}^{M}
	\left[
	w_{+}Y_{j}\log(\hat{Y}_{j}+\epsilon)
	+
	w_{-}(1-Y_{j})
	\log(1-\hat{Y}_{j}+\epsilon)
	\right],
	\label{eq:weighted_bce_loss}
\end{equation}
where \(M=BHW\), \(w_{+}\) and \(w_{-}\) control the contributions of lesion
and background pixels, respectively, and \(\epsilon\) ensures numerical
stability. The weights are set to \(w_{+}=5\) and \(w_{-}=1\).

The Dice loss is defined as
\begin{equation}
	\mathcal{L}_{\mathrm{Dice}}
	=
	1-
	\frac{
		2\sum_{j=1}^{M}Y_{j}\hat{Y}_{j}+\epsilon
	}{
		\sum_{j=1}^{M}Y_{j}
		+
		\sum_{j=1}^{M}\hat{Y}_{j}
		+
		\epsilon
	}.
	\label{eq:dice_loss}
\end{equation}

The final training objective is
\begin{equation}
	\mathcal{L}_{\mathrm{total}}
	=
	\lambda_{\mathrm{BCE}}
	\mathcal{L}_{\mathrm{WBCE}}
	+
	\lambda_{\mathrm{Dice}}
	\mathcal{L}_{\mathrm{Dice}},
	\label{eq:total_training_loss}
\end{equation}
where
\(
\lambda_{\mathrm{BCE}}
\)
and
\(
\lambda_{\mathrm{Dice}}
\)
control the contributions of the two loss terms.

The total loss supervises the final output of the adapted SAM decoder and
jointly optimizes all active trainable components. No auxiliary loss is applied
directly to the dense-prompt embedding.

\subsection{Dataset and Data Preparation}
\label{subsec:dataset_preprocessing}

The proposed method was evaluated on the MSSEG 2016 challenge dataset
\cite{commowick2021multiple}, which contains multimodal brain MRI scans from
53 patients with multiple sclerosis. The data were acquired at three imaging
centers using four MRI scanners from Siemens, Philips, and General Electric,
with magnetic field strengths of 1.5~T and 3~T. The official dataset split
contains 15 training subjects and 38 test subjects. Notably, scans acquired at
the Bordeaux center using the GE Discovery 3~T scanner are included only in
the test set, providing evaluation on data from a center and scanner not
represented in the training set.

FLAIR, pre-contrast T1-weighted, and T2-weighted MRI were used as
complementary modalities. The reference lesion masks were derived from
independent annotations provided by seven clinical experts and combined using
the LOP-STAPLE algorithm to obtain consensus reference masks.

We used the officially preprocessed version of the dataset. The provided
preprocessing includes non-local means denoising
\cite{coupe2008optimized}, registration of the MRI modalities to the FLAIR
image using BlockMatch \cite{commowick2012block}, brain extraction using
volBrain \cite{manjon2016volbrain}, and N4 bias-field correction
\cite{tustison2010n4itk}.

Each MRI volume was divided into axial slices for two-dimensional training.
Corresponding FLAIR, T1-weighted, and T2-weighted slices were stacked to form
a three-channel input. Each modality was independently normalized to the range
\([0,1]\) at the slice level. Image slices were resized to
\(256\times256\) pixels using bilinear interpolation, whereas nearest-neighbor
interpolation was used for the binary lesion masks.

During training, synchronized data augmentation was applied using the
Albumentations library. The augmentation pipeline included horizontal and
vertical flips, random \(90^\circ\) rotations, limited shift--scale--rotation,
elastic deformation, Gaussian noise, and random brightness and contrast
changes. Geometric transformations were applied identically to the MRI images
and corresponding masks, whereas intensity-based transformations were applied
only to the MRI inputs.

The 15 subjects in the official MSSEG 2016 training set were partitioned at
the subject level into 12 training subjects and 3 validation subjects, ensuring
that slices from the same patient did not appear in both subsets. The same
subject-level partition was used across all experiments. The 38 subjects in the
official test set were used for final evaluation.

\subsection{Implementation Details}
\label{subsec:implementation_details}

The proposed framework was implemented in Python using PyTorch and trained in
a CUDA-enabled environment on an NVIDIA A100 GPU. SAM with the ViT-B image
encoder was used as the foundation model, while HarDNet-85 was initialized
with ImageNet-pretrained weights. The dense-prompt branch, standard adapters,
HyPAdapters, and adapted SAM mask decoder were optimized according to the
two-stage training strategy described in Section~\ref{subsec:two_stage}.

The model was trained for 180 epochs. Stage 1 covered epochs 1--104, during
which the dense-prompt branch and decoder-side adaptation were optimized while
the SAM image encoder remained frozen. Stage 2 started at epoch 105, when the
image-encoder adapters were activated while the original pretrained encoder
parameters remained frozen.

A mini-batch size of four was used because of the memory requirements of the
combined SAM and HarDNet architecture. Gradients were accumulated over four
consecutive iterations, and the loss was divided by the accumulation factor
before each backward pass. This resulted in an effective batch size of 16.

The AdamW optimizer was used with component-specific learning rates and
weight-decay values. During Stage 1, the dense-prompt generation branch used a
learning rate of \(3\times10^{-4}\) with a weight decay of \(1\times10^{-4}\).
Standard and query-conditioned adapter parameters were optimized with a
learning rate of \(3\times10^{-4}\) and no weight decay. Trainable non-adapter
components of the SAM mask decoder and Two-Way Transformer used a learning rate
of \(1\times10^{-4}\) with a weight decay of \(1\times10^{-2}\), whereas any
remaining trainable SAM parameters used \(1\times10^{-5}\) with a weight decay
of \(1\times10^{-2}\).

Training was monitored on the validation subset using mean IoU. A
\texttt{ReduceLROnPlateau} scheduler operated in maximization mode with a
reduction factor of 0.5, patience set to 5, and a minimum learning rate of
\(1\times10^{-6}\). At the start
of Stage 2, the newly activated image-encoder adapter parameters were added to
the optimizer with a learning rate of \(1\times10^{-3}\) and no weight decay.
At this transition, the learning rates of the existing optimizer parameter
groups were reset to at least \(1\times10^{-4}\), and the scheduler state was
reset. The larger Stage-2 initialization rate was applied only to the
lightweight encoder-adapter parameters; the pretrained SAM image-encoder
backbone remained frozen. The checkpoint achieving the highest validation IoU
was retained for final evaluation.

To reduce the imbalance between lesion-containing and lesion-free slices, a
weighted random sampler with replacement was used during training. This
increased the sampling probability of lesion-containing slices during
optimization.

The hybrid training objective used equal weights for weighted binary
cross-entropy and Dice loss,
\(
\lambda_{\mathrm{BCE}}=\lambda_{\mathrm{Dice}}=0.5
\),
with a positive-class weight of \(w_{+}=5\) applied to lesion pixels in the
weighted binary cross-entropy term.

\subsection{Evaluation Protocol and Metrics}
\label{subsec:evaluation_metrics}

The selected checkpoint was evaluated on the 38 subjects of the official
MSSEG 2016 test set using the Dice similarity coefficient (DSC), intersection
over union (IoU), and pixel accuracy. DSC and IoU were considered the primary evaluation
metrics because they directly quantify the overlap between predicted and
reference lesion regions. Accuracy was reported as a complementary metric
because it can be dominated by background pixels in highly imbalanced lesion
segmentation tasks.

IoU was computed separately for each evaluated slice and subsequently averaged
over the test set; therefore, the reported value is referred to as mean IoU
(mIoU).

For evaluation, the predicted probability map
\(
\hat{\mathbf{Y}}
\)
was converted to a binary mask using a fixed threshold of 0.5:
\begin{equation}
	\tilde{Y}_{j}
	=
	\begin{cases}
		1, & \hat{Y}_{j}>0.5,\\
		0, & \hat{Y}_{j}\leq0.5,
	\end{cases}
	\label{eq:evaluation_threshold}
\end{equation}
where \(\hat{Y}_{j}\) and \(\tilde{Y}_{j}\) denote the predicted probability
and binary prediction for pixel \(j\), respectively.

Let \(TP\), \(FP\), \(FN\), and \(TN\) denote the numbers of true-positive,
false-positive, false-negative, and true-negative pixels. The overlap metrics
are defined as
\begin{equation}
	\mathrm{Dice}
	=
	\frac{2TP}{2TP+FP+FN},
	\qquad
	\mathrm{IoU}
	=
	\frac{TP}{TP+FP+FN},
	\label{eq:overlap_metrics}
\end{equation}
and pixel accuracy is defined as
\begin{equation}
	\mathrm{Accuracy}
	=
	\frac{TP+TN}{TP+TN+FP+FN}.
	\label{eq:accuracy_metric}
\end{equation}

Following the evaluation protocol, the metrics were computed separately for
each test slice and then averaged. Slices with empty ground-truth lesion masks
were excluded from the DSC and mIoU averages, whereas all test slices were
retained for accuracy computation.

\section{Results}
\label{sec:results}

This section evaluates the proposed framework through ablation experiments,
comparison with previous methods, and qualitative analysis on the MSSEG 2016
test set.

\subsection{Quantitative Results and Ablation Analysis}
\label{subsec:quantitative_results}

Table~\ref{tab:ablation} summarizes the input-modality, architectural, and
training-strategy ablations. Within each experiment, the data split and
remaining settings were kept unchanged, and only the investigated factor was
modified.

For the input-modality analysis, SAM with the dense-prompt branch was evaluated
using single-channel FLAIR, three-channel replicated FLAIR, and multimodal
T1+T2+FLAIR inputs. The single-channel configuration achieved a DSC of
43.68\% and an mIoU of 33.71\%, while replicating FLAIR across three channels
slightly reduced performance to 42.10\% and 32.12\%, respectively. In
contrast, multimodal input increased DSC to 52.44\% and mIoU to 41.33\%.
These results suggest that the improvement arises from
complementary multimodal information rather than the
number of input channels alone.

The architectural ablation shows that SAM evaluated without user-provided prompts or adaptation modules achieved a DSC of 21.20\% and an mIoU of 14.31\%. Standard bottleneck adapters improved these values to 36.48\% and 24.72\%, while the dense-prompt branch increased them to 52.44\% and 41.33\%. Combining dense guidance with standard adapters further improved DSC and mIoU to 61.62\% and 53.36\%. The addition of the query-conditioned HyPAdapter further increased DSC from 61.62\% to 71.49\% and mIoU from 53.36\% to 62.12\%, corresponding to improvements of 9.87 and 8.76 percentage points, respectively. These results suggest that query-conditioned adaptation provides additional benefits beyond standard bottleneck adapters within the proposed framework.

The training-strategy analysis compares single-stage joint optimization with
the proposed two-stage procedure. Single-stage training, in which all
trainable modules were activated from the beginning, achieved a DSC of
63.45\% and an mIoU of 57.33\%.

At the end of Stage 1, during which the SAM image encoder and its adapters
remain frozen, the model achieved a DSC of 66.39\% and an mIoU of 56.57\%.
Following encoder-side adaptation in Stage 2,
the selected checkpoint achieved a DSC of 71.49\%
and an mIoU of 62.12\%. Compared with single-stage training, the
complete two-stage strategy improved DSC and mIoU by 8.04 and 4.79 percentage
points. These results support progressively introducing encoder-side adaptation
after stabilizing the dense-guidance and decoder-side components.

Although the full model achieved a pixel accuracy of 99.91\%, this metric is
strongly influenced by the predominance of background pixels. DSC and mIoU are
therefore considered the primary indicators of segmentation performance.

\begin{table}[t]
	\centering
	\caption{Quantitative results and ablation analysis on the MSSEG 2016
		test set. The full model comprises SAM, the dense-prompt branch,
		standard adapters, and the query-conditioned HyPAdapter. The best
		result within each analysis is shown in bold.}
	\label{tab:ablation}
	
	\small
	\renewcommand{\arraystretch}{1.08}
	\setlength{\tabcolsep}{6pt}
	
	\begin{tabularx}{\linewidth}{
			@{}
			>{\raggedright\arraybackslash}X
			>{\centering\arraybackslash}c
			>{\centering\arraybackslash}c
			>{\centering\arraybackslash}c
			@{}
		}
		\toprule
		\textbf{Configuration}
		& \textbf{$\uparrow$ DSC (\%)}
		& \textbf{$\uparrow$ mIoU (\%)}
		& \textbf{$\uparrow$ Acc. (\%)} \\
		\midrule
		
		\multicolumn{4}{@{}l}{%
			\textbf{Input modality}
			\hspace{2pt}\textnormal{(SAM + dense-prompt branch)}} \\
		\cmidrule(lr){1-4}
		Single-channel FLAIR
		& 43.68 & 33.71 & -- \\
		
		Three-channel replicated FLAIR
		& 42.10 & 32.12 & -- \\
		
		T1 + T2 + FLAIR
		& \textbf{52.44} & \textbf{41.33} & -- \\
		
		\midrule
		\multicolumn{4}{@{}l}{\textbf{Architecture}} \\
		\cmidrule(lr){1-4}
		SAM
		& 21.20 & 14.31 & 56.61 \\
		
		SAM + standard adapters
		& 36.48 & 24.72 & 69.81 \\
		
		SAM + dense-prompt branch
		& 52.44 & 41.33 & 84.73 \\
		
		SAM + dense-prompt branch + standard adapters
		& 61.62 & 53.36 & 93.83 \\
		
		Full model
		& \textbf{71.49}
		& \textbf{62.12}
		& \textbf{99.91} \\
		
		\midrule
		\multicolumn{4}{@{}l}{\textbf{Training strategy}} \\
		\cmidrule(lr){1-4}
		Single-stage joint training
		& 63.45 & 57.33 & 98.61 \\
		
		Two-stage training: end of Stage 1
		& 66.39 & 56.57 & 98.76 \\
		
		Two-stage training: best checkpoint
		& \textbf{71.49}
		& \textbf{62.12}
		& \textbf{99.91} \\
		\bottomrule
	\end{tabularx}
\end{table}

\subsection{Comparison with Previous Methods}
\label{subsec:comparison}

Table~\ref{tab:comparison_msseg} compares the proposed framework with
representative MS lesion segmentation methods reported on MSSEG 2016. Since
DSC is the only metric consistently reported across the considered studies,
the comparison is restricted to this measure.

\begin{table}[t]
	\centering
	\caption{
		Comparison with representative methods evaluated on the MSSEG 2016 dataset.
		Reported results should be interpreted with caution because the studies employ different data splits, preprocessing pipelines, input modalities, reference annotations, and evaluation protocols.
		For McKinley et al., 63.80\% is the mean DSC reported against the seven individual MSSEG raters. The DenseLes result denotes the range of standard DSC values reported across different scanners.
	}
	\label{tab:comparison_msseg}
	\small
	\setlength{\tabcolsep}{5pt}
	\renewcommand{\arraystretch}{1.12}
	\begin{tabularx}{\linewidth}{Xlc}
		\toprule
		\textbf{Method} &
		\textbf{Dimensionality} &
		$\uparrow$\textbf{DSC (\%)} \\
		\midrule
		
		Valverde et al. \cite{valverde2016multiple}
		& 3D
		& 54.00 \\
		
		McKinley et al. \cite{mckinley2021simultaneous}
		& 3D-to-2D
		& 63.80 \\
		
		Badea et al. \cite{badea2025toward}
		& 2D
		& 60.20 \\
		
		Krishnan et al. \cite{krishnan2023multi}
		& 3D
		& 62.30 \\
		
		Sarica et al. \cite{sarica2023dense}
		& Multi-planar 2D
		& 67.27 \\
		
		Placidi et al. \cite{placidi2025context}
		& Multi-planar 2D
		& 73.00 \\
		
		DenseLes \cite{katona2026denseles}
		& Slice-wise 2D
		& 45.94--63.77 \\
		
		\midrule
		
		\textbf{Proposed Method}
		& \textbf{2D}
		& 71.49 \\
		
		\bottomrule
	\end{tabularx}
\end{table}

The proposed method achieved a DSC of 71.49\%. This value is competitive with
representative results reported on MSSEG 2016, while differences in reference
annotations and evaluation protocols prevent a strict numerical ranking across
studies. The proposed result was obtained using individual 2D slices without
explicitly modeling inter-slice volumetric context.

Unlike conventional task-specific CNN architectures, the proposed framework
adapts a pretrained foundation model for fully automatic MS lesion
segmentation. The dense-prompt branch removes the need for manual prompts,
while the adaptation modules enable domain-specific refinement without fully
fine-tuning the SAM image encoder.

\subsection{Qualitative Analysis}
\label{subsec:qualitative}

\begin{figure}[t]
	\centering
	\includegraphics[width=\linewidth]{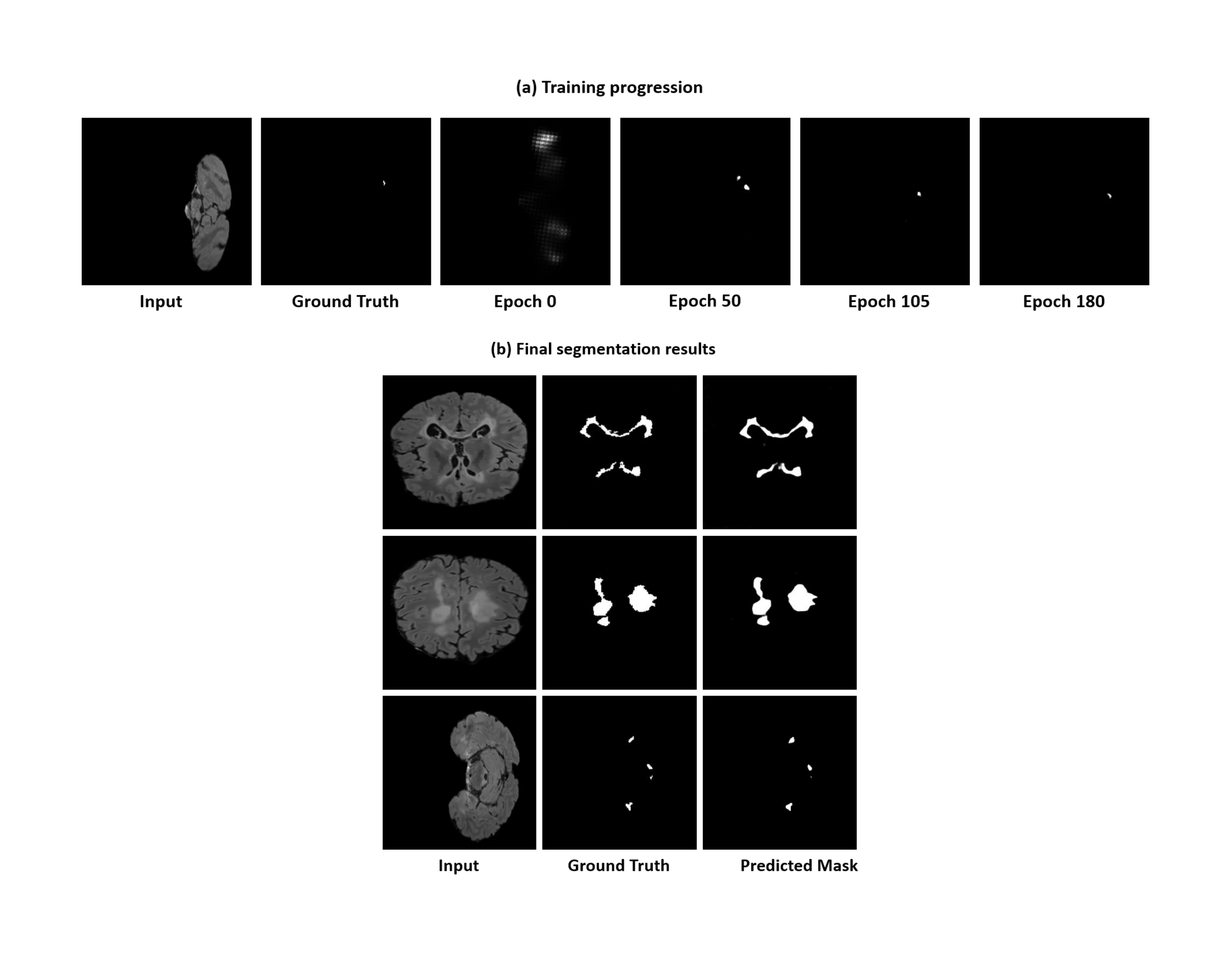}
	\caption{
		Qualitative analysis of the proposed framework on the MSSEG 2016
		dataset.
		\textbf{(a)} Evolution of the prediction map for a fixed training slice
		at epochs 0, 50, 105, and 180, where epoch 105 corresponds to the
		transition to the second training stage.
		\textbf{(b)} Representative final segmentation results for different
		test slices. Each row shows the input FLAIR image, ground-truth
		annotation, and predicted lesion mask.
	}
	\label{fig:qualitative_results}
\end{figure}

Figure~\ref{fig:qualitative_results} presents the evolution of the prediction
map during training and representative final results on different test slices.

As shown in Fig.~\ref{fig:qualitative_results}(a), the initial prediction is
diffuse and spatially unstructured. By epoch 50, the response becomes more
localized around the lesion, and later epochs progressively suppress unrelated
activations. The prediction at epoch 180 more closely
preserves the target region, consistent with the improvement observed after Stage 2.

The examples in Fig.~\ref{fig:qualitative_results}(b) show substantial
agreement between the predicted and reference lesion regions across different
anatomical slices. The model generally localizes the major lesion regions and
recovers their overall spatial structure. Remaining errors are mainly observed
for thin, fragmented, or low-contrast lesions, where slight under- or
over-segmentation may occur.

\section{Discussion}
\label{sec:discussion}

The ablation results show that the main components of the proposed framework
address complementary limitations of directly applying SAM to MS MRI. Dense
guidance provides lesion-specific spatial information without manual prompts,
while standard and query-conditioned adapters improve adaptation to the
medical-image domain. Their combination produced the highest segmentation
performance.

The experiments also support the proposed optimization strategy. Activating
all trainable modules from the beginning resulted in a DSC of 63.45\% and an
mIoU of 57.33\%, whereas progressively introducing encoder-side adaptation
increased these values to 71.49\% and 62.12\%. In addition, the multimodal
ablation confirms that combining T1, T2, and FLAIR provides complementary
information beyond that obtained by simply replicating a single modality.

Several limitations remain. First, the framework processes 2D slices
independently and therefore does not exploit anatomical continuity between
adjacent slices, which may affect small or fragmented lesions. Second, the
model was developed and evaluated on the relatively limited MSSEG 2016
dataset. Although the dataset includes multiple scanners and acquisition
centers, evaluation on larger independent multicenter cohorts is needed to
better establish generalizability.

The framework is also computationally demanding because SAM, the dense-prompt
branch, and the adaptation modules operate jointly. Although adapter-based
tuning avoids full fine-tuning of the foundation model, the overall training
procedure still requires substantial memory and computation. Finally, thin,
low-contrast, and very small lesions may remain under-segmented, while
visually similar tissues can occasionally produce false-positive responses.

\section{Conclusion}
\label{sec:conclusion}

This study presented a fully automatic SAM-based framework for MS lesion
segmentation in multimodal MRI. The proposed approach combines image-conditioned
dense guidance with lightweight adaptation of the SAM architecture, enabling
prompt-free segmentation while keeping the pretrained image-encoder backbone frozen. A
two-stage optimization strategy was further used to progressively introduce
encoder-side adaptation.

On the MSSEG 2016 dataset, the complete framework achieved a DSC of 71.49\%,
an mIoU of 62.12\%, and a pixel accuracy of 99.91\%. Ablation experiments
demonstrated the complementary contributions of multimodal MRI, dense spatial
guidance, standard adapters, query-conditioned adaptation, and the two-stage
training strategy. Qualitative results further showed that the model can
localize the main lesion regions with substantial agreement with the reference
annotations.

These findings demonstrate the potential of adapting prompt-based foundation
models to fully automatic MS lesion segmentation through learned spatial
guidance and lightweight domain adaptation. Future work will investigate
inter-slice or volumetric context, more efficient dense-guidance modules, and
medical-domain foundation models. Evaluation on larger independent multicenter
datasets is also needed to further assess generalizability and potential
clinical applicability.

\section*{Statements and Declarations}
\paragraph*{Funding}
The authors declare that no funds, grants, or other support were received during the preparation of this manuscript.

\paragraph*{Competing Interests}
The authors declare no competing interests.

\paragraph*{Ethics statement}
\label{subsec:ethics}
This study is a secondary analysis of the de-identified MSSEG 2016 challenge
dataset and involved no new participant recruitment, intervention, or
prospective collection of clinical data. The dataset originates from the French
Multiple Sclerosis Registry (OFSEP) framework. OFSEP reports approval for
storing clinical, biological, and imaging data for research purposes, with
data confidentiality and safety managed according to the recommendations of
the French Commission Nationale de l'Informatique et des Libert{\'e}s (CNIL).
Enrolled participants provide informed consent for the use of their data for
research \cite{vukusic2020ofsep}. The MSSEG 2016 data are distributed
through the Shanoir platform under a data-use agreement designed to comply with
applicable data-protection requirements \cite{commowick2021multiple}. The
present authors analysed only the de-identified challenge data, had no access
to direct participant identifiers, and conducted no new human-participant
procedures as part of this secondary analysis.

\paragraph*{Data availability}

The MSSEG 2016 dataset used in this study is available through the Shanoir platform under controlled access. The dataset can be accessed via the Shanoir public portal at \url{https://shanoir.irisa.fr/shanoir-ng/welcome} by locating ``MSSEG 2016 -- MS lesions segmentation challenge of MICCAI 2016'' and selecting ``Request an access''. 
Access is subject to the applicable Data Usage Agreement.

\paragraph*{Code availability}
The custom code used to implement the proposed framework and conduct the
experiments is available from the corresponding author upon reasonable
request.

\paragraph*{Author Contributions}
S.M. conceived and implemented the methodology, conducted the experiments and
analyses, prepared the figures, and drafted the manuscript.
M.M. contributed to the conceptual development of the study, provided scientific
guidance, and critically reviewed and revised the manuscript.
M.S. supervised the study and reviewed and revised the manuscript.
All authors reviewed and approved the final manuscript.

% Bibliography is embedded directly for submission-system portability.

\end{document}